\documentclass[11pt]{article}
\usepackage{style}
\usepackage{shortcuts}

\declaretheorem[numberlike=theorem]{claim}
\crefname{claim}{Claim}{Claims}
\newenvironment{claimproof}{\begin{proof}}{\end{proof}}

\title{Text-to-Pattern Hamming Distances in Time $O(n^{3/2 - \epsilon})$}
\author{Nick Fischer\\[1pt]\parbox{.4\textwidth}{\centering\small Max Planck Institute for Informatics}
  \and Ce Jin\\[1pt]\parbox{.4\textwidth}{\centering\small UC Berkeley}
  \and Adam Polak\\[1pt]\parbox{.4\textwidth}{\centering\small Bocconi University}
  \and Przemys{\l}aw Uzna\'nski\\[1pt]\parbox{.4\textwidth}{\centering\small Pathway}}
\date{}

\begin{document}
\maketitle

\begin{abstract}
Given a text of length~$n$ and a pattern of length~$m$ over an arbitrary alphabet, the Text-to-Pattern Hamming Distances problem asks to compute the number of mismatches between the pattern and each length-$m$ substring of the text.
We give a deterministic algorithm for this problem running in time~$O(n^{3/2 - \epsilon})$ for some constant~$\epsilon > 0$. By a standard argument, this also implies a running time $O(nm^{1/2-\epsilon})$.
Our techniques also lead to polynomial improvements for the $k$-bounded version of the problem and Min-Max Convolution. 
\end{abstract}

\begin{ai}
The main result of this paper was obtained by ChatGPT Astra~6. The authors prompted it independently of one another, and obtained different proofs. They also used \mbox{ChatGPT} Astra~6 and Claude Opus~5 in preparing the manuscript, and they take full responsibility for its contents.
\end{ai}

\tableofcontents
\pagebreak

\section{Introduction} \label{sec:intro}
We revisit the \emph{Text-to-Pattern Hamming Distances} problem: given a text~$T\in \Sigma^n$ and a pattern~\mbox{$P\in \Sigma^m$} ($1 \leq m \leq n$) over an arbitrary alphabet $\Sigma$ of size $|\Sigma|\le n^{O(1)}$, 
the goal is to compute the Hamming distance between~$P$ and every length-$m$ substring of~$T$.
For simplicity, we take~$n = 2m$ throughout. For general lengths, the folklore reduction groups consecutive shifts into blocks of~$m$ (the last possibly shorter) and pads each text window to length~$n' = 2m$, giving at most~$\ceil{n/m}$ instances.
This problem is also studied under different names: Pattern Matching with Mismatches or Approximate Pattern Matching, and it is known to be equivalent to several convolution problems, e.g., Equality Convolution, Dominance Convolution, and $\ell_1$-Convolution~\cite{VW15,LabibUW19}.

For constant-size alphabets, Fischer and Paterson~\cite{FischerP74} gave an~$O(n \log n)$-time algorithm by running one convolution (via fast Fourier transforms, FFT) per alphabet symbol.
 For arbitrary alphabets, Abrahamson~\cite{Abrahamson87} and Kosaraju~\cite{Kosaraju87} independently gave~$O(n^{3/2} \sqrt{\log n})$-time algorithms.
Since then, only logarithmic improvements to this time bound have been obtained: Chan, Jin, Vassilevska Williams and Xu~\cite{Chan0WX23} gave a Las Vegas algorithm that runs in time~$O(n^{3/2})$ with high probability. Jin and Xu~\cite{JinX24} gave a deterministic~$O(n^{3/2} \sqrt{\log\log n})$-time algorithm.
An intriguing question is:
\begin{center}
\textit{Can Text-to-Pattern Hamming Distances be solved in time $O(n^{3/2 - \epsilon})$, for some constant $\epsilon>0$?}
\end{center}

Via a simple fine-grained reduction attributed to Indyk (see, e.g., \cite{Clifford09,GawrychowskiU18}), any such
algorithm can be immediately turned into an algorithm for Boolean matrix multiplication in $O(n^{3-2\epsilon})$ time. This suggests that a good way to attack this problem is to somehow use fast matrix multiplication, but so far there has been no success. 
The lack of a faster algorithm for Text-to-Pattern Hamming Distances has become a bottleneck for several related problems, including
interval-restricted convolution~\cite{BringmannN20} and Hamming distance oracles~\cite{BonehFGKP26}.

Text-to-Pattern Hamming Distances 
is equivalent to the Equality Convolution problem~\cite{LabibUW19},
which belongs to the family of ``intermediate'' convolution problems whose complexities have been stuck at $\tilde O(n^{3/2})$ for a long time.\footnote{We write~$\tilde O$ to hide polylogarithmic factors.}
Examples include Dominance Convolution, Min-Max Convolution, Min-Witness Convolution, and Monochromatic Convolution~\cite{LabibUW19,LincolnPW20}.
Among them, Monochromatic Convolution
and Min-Witness Convolution have very recently been solved in time~$n^{3/2 - \Omega(1)}$ following the breakthrough 3SUM algorithm~\cite{AlmanW26}.

The $(1 + \epsilon)$-approximate version of Text-to-Pattern Hamming Distances has also been studied extensively~\cite{Karloff93,Indyk98,KopelowitzP15,KopelowitzP18,ChanGKKP20,Chan0WX23,FischerJX25,FischerKN26,Uznanski26rect,Uznanski26}.

\paragraph{Our results}
We give a polynomial improvement for Text-to-Pattern Hamming Distances.

\begin{restatable}[Text-to-Pattern Hamming Distances]{theorem}{thmhamming} \label{thm:hamming}
There is a constant~$\epsilon > 0$ such that Text-to-Pattern Hamming Distances can be solved deterministically in time~$O(n^{3/2 - \epsilon})$.
\end{restatable}
Naturally, this polynomial improvement automatically transfers to Equality Convolution and other equivalent problems~\cite{VW15,LabibUW19}.

We derive \cref{thm:hamming} as an immediate corollary of our main technical ingredient, which gives a nontrivial algorithm for computing the sum of convolutions of sparse vectors by exploiting the non-rigidity of the Fourier transform matrices (see \cref{sec:decomposition}). Recall that the \emph{convolution} of two vectors $a,b$ is another vector defined by $(a * b)[z] := \sum_{x + y = z} a[x] \cdot b[y]$.

\begin{restatable}[Sum of Sparse Convolutions]{theorem}{thmsum} \label{thm:sum}
For every constant~$\delta > 0$ there is a constant~$\epsilon > 0$ such that, given~$L$ pairs of vectors~$a_\ell, b_\ell \in \Field^N$ in sparse representation with~$t$ nonzero entries in total, we can compute the vector~\smash{$\sum_{\ell \in [L]} a_\ell * b_\ell$} in time~$\tilde O\parens[\big]{(t + N) \cdot N^\delta + N^{1 - \epsilon} \cdot L}$. Here we assume that~$\Field$ is a field of characteristic zero or larger than~$N$, and that field operations take unit time.
\end{restatable}

We also give two other applications of \cref{thm:sum}:
\begin{itemize}
  \item A polynomial improvement in~$n$ over~\cite{GawrychowskiU18,ChanGKKP20,Chan0WX23} for $k$-bounded Text-to-Pattern Hamming Distances when~$k \geq n^{1/2 + \eta}$ for any fixed~$\eta > 0$ (see \cref{sec:hamming-bounded}).
  \item An $O(n^{3/2 - \epsilon})$-time algorithm for Min-Max Convolution (see \cref{sec:min-max-convolution}).
\end{itemize}
We note that, via a folklore reduction (see, e.g., \cite{LincolnPW20}), that last result implies an $O(n^{3/2 - \epsilon})$-time algorithm also for Min-Witness Convolution~\cite{LingasP18}. Recently, a running time of the same form has already been obtained: the truly subquadratic 3SUM algorithm~\cite{AlmanW26} implies a polynomial improvement for the Monochromatic Convolution problem~\cite{LincolnPW20}, and a known reduction from Min-Witness Product to Monochromatic Triangle~\cite{LincolnPW20} easily generalizes to a reduction from Min-Witness Convolution to Monochromatic Convolution.

\section{Technical Overview} \label{sec:overview}

In this section we highlight the main conceptual ideas behind our algorithm.

We first recall the classic~$\tilde O(n^{3/2})$-time algorithm of Abrahamson~\cite{Abrahamson87} and Kosaraju~\cite{Kosaraju87}. Instead of mismatches, the algorithm counts the matches at every shift and subtracts their number from the pattern length $m$ in order to obtain the Hamming distance. Let~$\tau \coloneqq \sqrt n$. We call a symbol \emph{light} if it occurs at most~$\tau$ times in the pattern, and \emph{heavy} otherwise. For each position~$i$ of the text with a light symbol, the algorithm lists the at most~$\tau$ positions $j$ of the pattern with the same symbol. Each such pair contributes one match at shift $i - j$, provided that~$0 \leq i - j \leq m$. This takes time~$O(n \tau) = O(n^{3/2})$. Then, for each of the $L = O(n / \tau)$ heavy symbols $\ell$, let~$a_\ell \in \{0,1\}^n$ and~$b_\ell \in \{0,1\}^m$ be the indicator vectors of the occurrences of $\ell$ in the text and in the reversed pattern, respectively. The number of matches due to heavy symbols at shift~$i$ is the entry at position~$i + m - 1$ of the vector
\[ M \coloneqq \sum_\ell a_\ell * b_\ell, \]
where $*$ denotes convolution, i.e., $(a * b)[z] \coloneqq \sum_{x + y = z} a[x] \cdot b[y]$.
The algorithm computes each of the~$L$ convolutions in time~$O(n \log n)$ by the Fast Fourier Transform (FFT). This gives a total running time of~$\tilde O(n \tau + n L) = \tilde O(n^{3/2})$.

Our improvement concerns the heavy symbols. We exploit the fact that we only need the sum~$M$ of the~$L$ convolutions. Computing~$M$ faster allows us to lower the threshold~$\tau$ to~$n^{1/2 - \epsilon}$, which in turn speeds up the first part of the algorithm (enumeration of matches of light symbols).

\paragraph{Fourier transform}
Let us first recall how the Fourier transform helps compute a single convolution~$a * b$. Let~$N$ be the smallest power of two with~$N \geq 2n$, and pad~$a$,~$b$ and~$a * b$ with zeros to length~$N$. The $N$-by-$N$ \emph{Fourier matrix}~$F_N$ has entries~$F_N[f, x] \coloneqq \omega^{f \cdot x}$, where~$\omega$ is a primitive~$N$-th root of unity. We call the vector $F_N a$ the \emph{Fourier transform} of~$a$. By the convolution identity, for every $f$ we have
\[  (F_N (a * b))[f] = \sum_{x,y} \omega^{f(x + y)} a[x] \cdot b[y]
  = (F_N a)[f] \cdot (F_N b)[f]. \]
Thus, we can compute the Fourier transforms of~$a$ and~$b$, multiply them entrywise, and apply the inverse Fourier transform $F_N^{-1}$ to the result. Of course, even writing down~$F_N$ would take time~$\Theta(N^2)$, but via the FFT one can compute the Fourier transform (and the inverse) in time~$O(N \log N)$.

Returning to the heavy symbols, by linearity we can sum the entrywise products before applying the inverse Fourier transform. Thus, it suffices to compute
\[ (F_N M)[f] = \sum_\ell (F_N a_\ell)[f] \cdot (F_N b_\ell)[f] \]
for every $f$ (and then apply a single inverse Fourier transform). But we still have~$2L$ forward transforms to compute. Even if~$a_\ell$ has just one nonzero entry, \emph{all} entries of~$F_N a_\ell$ are nonzero. How can we compute the above sums without writing down all~$2 N L$ entries?

\paragraph{Matrix (non-)rigidity}
Our algorithm exploits the \emph{non-rigidity} of Fourier matrices. The \emph{rigidity} of a matrix at rank~$r$, introduced by Valiant~\cite{Valiant77}, is the minimum number of entries we need to change to reduce its rank to at most~$r$. We call the matrix \emph{$(r,h)$-rigid} if this number is at least~$h$. Equivalently, in every decomposition of the matrix as~$S + UV$, where~$U$ has~$r$ columns and~$V$ has~$r$ rows, the matrix~$S$ must have at least~$h$ nonzero entries. A random~$N \times N$ matrix has rigidity~$h=(N - r)^2$~\cite{Valiant77}, but an efficient explicit construction with $r = N / \log\log N$ and, say, $h=N^{1.0001}$ remains open.

Fourier matrices were long considered promising candidates for such a rigidity lower bound. However, Dvir and Liu~\cite{DvirL20} showed that Fourier matrices are not that rigid: for every constant~\mbox{$\delta > 0$} and all sufficiently large~$N$, one can reduce the rank of~$F_N$ to at most~$N/\log \log N$ by changing at most~$N^\delta$ entries in each row and column.

\paragraph{Into a dream world}
To see how non-rigidity helps, suppose for a moment that we were given a decomposition~$F_N = S + UV$ with much better parameters. Let~$s$ be the maximum number of nonzero entries in a column of~$S$, and let~$r$ be the number of columns of~$U$ and rows of~$V$, say with~$s, r \leq N^{0.1}$.

Recall that we are interested in $F_N a_\ell = Sa_\ell + U(Va_\ell)$ (and analogously for $b_\ell$), and that all~$a_\ell$'s and~$b_\ell$'s have in total $O(n)$ ones (and zeros everywhere else). By adding up the columns corresponding to the nonzero entries of our vectors, we can compute~$S a_\ell$, $V a_\ell$, $S b_\ell$, and~$V b_\ell$, for all~$\ell$, in total time~$O(n(s + r))$.

Now, in order to compute $F_NM$, we expand~$(F_N M)[f]$ into four terms as follows.
\begin{alignat*}{3}
  (F_N M)[f] &= \mathrlap{\sum_\ell \big((Sa_\ell)[f]+(UVa_\ell)[f]\big)
  \cdot\big((Sb_\ell)[f]+(UVb_\ell)[f]\big)} \\
  &= {} && \sum_\ell (S a_\ell)[f] \cdot (S b_\ell)[f]
   & {} + {} & \sum_\ell (S a_\ell)[f] \cdot (UV b_\ell)[f] \\
  && {} \ + {} & \sum_\ell (UV a_\ell)[f] \cdot (S b_\ell)[f]
   & {} \ + {} & \sum_\ell (UV a_\ell)[f] \cdot (UV b_\ell)[f].
\end{alignat*}
For the first three terms, it suffices to go over the~$O(n s)$ nonzero entries of the sparse parts~$S a_\ell$ and~$S b_\ell$. For instance, for each nonzero entry~$(S a_\ell)[f]$ we compute~$(UV b_\ell)[f]$ in time~$O(r)$ by multiplying row~$f$ of~$U$ with~$V b_\ell$. Thus, the contribution of the first three terms, for all $f$'s, can be computed in total time $O(nsr)$. What about the fourth term? Writing~$u_f$ for the $f$-th row of~$U$, we have
\[\sum_\ell (UV a_\ell)[f] \cdot (UV b_\ell)[f] = u_f \Big(\sum_\ell (V a_\ell) (V b_\ell)^T\Big) u_f^T.\]
The point is that the~$r$-by-$r$ matrix in parentheses is the same for all $f$'s. We compute it once in time~$O(L r^2)$, and then spend time~$O(r^2)$ per single $f$. Thus, by postponing the multiplication by~$U$ until after summing over~$\ell$, we could compute~$M$ in time~$O(n s r + N r^2) = O(n^{1.2})$, even if we treated all symbols as heavy. 

Last, we note that even if $r$ were a bit larger, say $N^{0.3}$, we could still use essentially the same approach. However, instead of computing the fourth term naively in time $O(Nr^2)=O(n^{1.6})$, we would need to use fast rectangular matrix multiplication. Actually, we would use it twice: the first time to compute the $r$-by-$r$ matrix in parentheses, and the second time to multiply it by $u_f$ for all $f$'s at once. This last example illustrates why our final algorithm uses rectangular matrix multiplication.

\paragraph{Back to reality}
Unfortunately, such a dream decomposition is too good to be true.\footnote{In fact, we must have~$(r + 1)(s + 1) > N$, ruling out~$s, r \leq N^{0.1}$. Otherwise, in the first~$r + 1$ columns of~$S$ at most~$(r + 1)s$ rows contain a nonzero entry, leaving at least~$r + 1$ all-zero rows in these columns. On any~$r + 1$ of these rows the corresponding submatrix of~$F_N$ is a Vandermonde matrix of rank~$r + 1$, yet it coincides with a submatrix of~$UV$ of rank at most~$r$, a contradiction.} In reality, with the parameters given by the known non-rigidity results~\cite{DvirL20,Alman21,Kivva21}, we could not even write down the factors $U$ and $V$ for $F_N$ in the desired time, let alone compute them. The solution is to follow the same idea, but to decompose a \emph{smaller} Fourier matrix. Specifically, we fix a large constant~$p$, we pad to the smallest power~$N = p^d$ of~$p$ with~$N \geq 2n$, and we convolve over~$\Int_p^d$. Then, for a large constant $k$, we think of $\Int_p^d$ as a $k$-dimensional grid with each side being~\smash{$\Int_p^{d/k}$}, and we decompose only the much smaller Fourier matrix of~\smash{$\Int_p^{d/k}$}. Then, we can apply the idea from the dream world one dimension at a time (see \Cref{sec:group} for details).

\paragraph{Simulating carries}
We can now compute convolutions on the $\Int_p^d$ grid, where positions are added digit by digit modulo $p$. The only difference from adding positions as integers is that we lose the carries. A natural idea for a fix is to guess the carries between consecutive digits, as is standard in many fine-grained reductions (e.g.,~\cite{AbboudLW14}). Unfortunately, this would multiply the~$N^{1 - \epsilon} L$ term in the running time of \cref{thm:group} by~$2^d$, more than offsetting the speedup we achieved. Only in dealing with this last problem do some of the very recent AI-driven ideas come into play, specifically, an idea that also appears in the two refutations of the Exponential Time Hypothesis (ETH)~\cite{OpenAI26,Claude26}.

We are still going to spend time $2^{O(d)}$ to guess carries, though not by performing $2^d$ independent sums of convolutions over $\Int_p^d$, but instead by computing one such sum, where the sparsity of each vector has increased by a factor of $2^{O(d)}$. Specifically, we replace each nonzero entry by~$2^{O(d)}$ entries on the grid, one for each way of applying carries to the digits of its position alone, and we give each of them a weight. These weights are products of certain binomial coefficients, chosen in such a way that only the correctly guessed carries contribute weight $1$, and all incorrectly guessed carries contribute weight $0$ (see \cref{lem:carries}). The recent refutations of ETH also exploit binomial coefficients this way: implicitly in OpenAI's version~\cite[Eq.~(4.7)]{OpenAI26} by truncating the binomial expansion of~$(1 - 2)^a$ to interpolate parity on an interval, and explicitly in Anthropic's version~\cite[Appendix~B, Proof of Lemma~10]{Claude26}. In these proofs and in ours, Vandermonde's identity allows one to express the desired quantity as a product~$\prod_i \binom{n_i}{k_i}$ of ordinary binomial coefficients with~\mbox{$\sum_i n_i = \sum_i k_i$}. The simple insight is that this is one if and only if $n_i = k_i$ for all $i$, and zero otherwise.

\section{Preliminaries} \label{sec:preliminaries}
We use a word RAM with~$\Theta(\log n)$-bit words. We write~$[n] = \set{0, \dots, n - 1}$. For a vector~$w$ of integers we occasionally write~$|w|$ for the sum of its entries. For a statement~$P$, we write~$[P]$ for the number that is~$1$ if~$P$ holds, and~$0$ otherwise. We index vectors and matrices by arbitrary finite sets: for finite sets~$X$ and~$Y$, a vector~$a \in \Field^X$ has the entries~$a[x]$ for~$x \in X$, and a matrix~$A \in \Field^{X \times Y}$ has the entries~$A[x, y]$ for~$x \in X$ and~$y \in Y$. We abbreviate~$\Field^{[n]}$ and~$\Field^{[n] \times [m]}$ by~$\Field^n$ and~$\Field^{n \times m}$, respectively.

\subsection{Non-Rigidity of Kronecker Products} \label{sec:decomposition}
Let $\Field$ be a field. The \emph{Kronecker product} of matrices $A_1 \in \Field^{X_1 \times Y_1}, \dots, A_d \in \Field^{X_d \times Y_d}$ is the matrix~$A_1 \otimes \dots \otimes A_d$ whose rows are indexed by tuples $x \in X_1 \times \dots \times X_d$, whose columns are indexed by tuples $y \in Y_1 \times \dots \times Y_d$, and whose entries are
\begin{equation*}
  (A_1 \otimes \dots \otimes A_d)[x, y] = A_1[x_1, y_1] \cdots A_d[x_d, y_d].
\end{equation*}
We write~$A^{\otimes d}$ for the Kronecker product of~$d$ copies of~$A$. Recall that Kronecker products are multiplied factor by factor, $(A_1 \otimes \dots \otimes A_d)(B_1 \otimes \dots \otimes B_d) = (A_1 B_1) \otimes \dots \otimes (A_d B_d)$.

We rely on the fact that every Kronecker product of small matrices is the sum of a sparse matrix and a low-rank matrix. Matrices without such a decomposition are called \emph{rigid}, so in other words, Kronecker products are not rigid. This fact is known: Alman~\cite{Alman21} proved that Kronecker products of constant-size matrices are not rigid, even when the sparse matrix is required to have few nonzero entries in every row and column, and Kivva~\cite{Kivva21} improved the bounds. In fact, we only require this fact for Kronecker powers of Fourier matrices, and for these matrices the required bound was shown even earlier by Dvir and Liu~\cite{DvirL20}. For completeness, we give a simple proof in the same spirit as Alman and Kivva in \cref{sec:non-rigidity-proof}.

\begin{restatable}[Non-Rigidity of Kronecker Products~\cite{Alman21,Kivva21}]{lemma}{lemdecomposition} \label{lem:decomposition}
Let~$q \geq 2$ and~$d \geq 1$ be integers, and let $A_1, \dots, A_d \in \Field^{q \times q}$. Then we can write $A_1 \otimes \dots \otimes A_d = S + UV$, where
\begin{itemize}
  \item~$S$ has at most~$2^{O(d)}$ nonzero entries in every row and in every column, and
  \item~$U$ has~$r$ columns and~$V$ has~$r$ rows, for some~\smash{$r \leq q^d / 2^{\Omega_q(d)}$}.
\end{itemize}
Moreover, the matrices~$S$,~$U$ and~$V$ can be computed in time~$O(q^{3d})$.
\end{restatable}

To appreciate this lemma, note that the constant hidden in~$2^{O(d)}$ does not depend on~$q$, so for large~$q$ the matrix~$S$ is very sparse in comparison to its size~$q^d$. In contrast, the constant hidden in~\smash{$2^{\Omega_q(d)}$} depends on~$q$. So the rank of~$UV$ is smaller than the full rank~$q^d$ only by a small factor, but for every fixed~$q$ this factor is polynomial in the size~$q^d$. Note also that the lemma assumes nothing about the matrices~$A_i$: they may differ from each other, and they may be singular.

\subsection{Fourier Transforms} \label{sec:fourier}
Let~$p \geq 2$ be an integer, and assume that~$\Field$ contains a primitive $p$-th root of unity~$\omega$, that is, an element with~$\omega^p = 1$ and~$\omega^j \neq 1$ for all~$0 < j < p$. The \emph{Fourier matrix} is the matrix~\smash{$F_p \in \Field^{\Int_p \times \Int_p}$} with entries~\smash{$F_p[f, x] = \omega^{f x}$}, which is well-defined as~$\omega^p = 1$. Recall that for a vector~\smash{$a \in \Field^{\Int_p}$}, the vector~$F_p \, a$ is called the \emph{Fourier transform} of~$a$, and that the elements~$f \in \Int_p$ that index it are called \emph{frequencies}. The Fourier transform turns convolutions into entrywise products, which we use in the following form:

\begin{fact}[Convolution Identity] \label{fact:fourier-single}
For all vectors~\smash{$a, b, c \in \Field^{\Int_p}$}, we have
\begin{equation*}
  \sum_{\substack{x, y, z \in \Int_p\\x + y = z}} a[x] \cdot b[y] \cdot c[z] = \frac{1}{p} \sum_{f \in \Int_p} (F_p \, a)[f] \cdot (F_p \, b)[f] \cdot (F_p \, c)[-f].
\end{equation*}
\end{fact}

More generally, we consider vectors that are indexed by the group~\smash{$\Int_p^d$}, in which elements are added coordinate by coordinate. The Fourier matrix of this group is the Kronecker power~\smash{$F_p^{\otimes d}$}, with entries
\begin{equation*}
  F_p^{\otimes d}[f, x] = \omega^{f_1 x_1 + \dots + f_d x_d}.
\end{equation*}
As before, for a vector~\smash{$a \in \Field^{\Int_p^d}$} we call~\smash{$F_p^{\otimes d} a$} the Fourier transform of~$a$, and we refer to the elements~\smash{$f \in \Int_p^d$} as frequencies. The convolution identity holds in the same form:

\begin{fact}[Convolution Identity over~$\Int_p^d$] \label{fact:fourier}
Let~\smash{$F = F_p^{\otimes d}$}. For all vectors~\smash{$a, b, c \in \Field^{\Int_p^d}$}, we have
\begin{equation*}
  \sum_{\substack{x, y, z \in \Int_p^d\\x + y = z}} a[x] \cdot b[y] \cdot c[z] = \frac{1}{p^d} \sum_{f \in \Int_p^d} (F a)[f] \cdot (F b)[f] \cdot (F c)[-f].
\end{equation*}
\end{fact}

Finally, we can compute~\smash{$F_p^{\otimes d} a$} by applying~$F_p$ along each coordinate in turn. For each of the~$d$ coordinates, this requires~$p^{d-1}$ matrix-vector products of size~$p$, each taking time~$O(p^2)$, for a total time of~$O(d p \cdot p^d)$.
For background on the discrete Fourier transform and the FFT, see~\cite[Section~8.2]{von-zur-gathen-gerhard-2013}.

\subsection{Matrix Multiplication} \label{sec:matrix-multiplication}
We write~$\MM(n, K, m)$ for the time to multiply an~$n \times K$ matrix with a~$K \times m$ matrix. We use fast matrix multiplication for very elongated matrices. In this regime, the running time is almost linear in the input size~$n^{1 + \kappa}$:

\begin{fact}[Rectangular Matrix Multiplication~\cite{LottiR83}] \label{fact:rect-mm}
For every~$\epsilon > 0$ there is some~$\kappa \geq 1$ such that~$\MM(n, n^\kappa, n) = O(n^{1 + \kappa + \epsilon})$.
\end{fact}

More precisely, any fixed~$\kappa > \frac{1}{4\epsilon}$ suffices~\cite{Uznanski26mm,AmanovBZ26}.

\subsection{The Baur--Strassen Theorem} \label{sec:partial-derivatives}
We call an algorithm \emph{algebraic} in inputs~$v_1, \dots, v_n \in \Field$ if it accesses these values only by arithmetic operations, and if the sequence of these operations does not depend on the values. Baur and Strassen showed that such an algorithm can be turned into one that additionally computes all partial derivatives of its output, at the cost of only a constant factor:

\begin{fact}[Baur--Strassen~\cite{BaurS83}] \label{fact:derivatives}
Suppose that an algorithm is algebraic in~$v_1, \dots, v_n$ and computes a polynomial~$f(v_1, \dots, v_n)$. Then all partial derivatives~$\partial f / \partial v_1, \dots, \partial f / \partial v_n$ can be computed in the same time, up to a constant factor.
\end{fact}

\section{Sum of Sparse Convolutions} \label{sec:sum}
Throughout, we work over some field $\Field$ of characteristic zero or larger than the input length~$N$ (for our applications we will always take $\Field = \Field_P$ for some prime $P = \Theta(N)$ that can be computed in deterministic time $\tilde O(N)$).

The \emph{convolution} of two vectors~$a, b \in \Field^N$ is the vector~$a * b \in \Field^{2N - 1}$ with entries
\begin{equation*}
  (a * b)[z] = \sum_{x + y = z} a[x] \cdot b[y].
\end{equation*}
The goal of this section is to compute the sum of many convolutions at once. Specifically, the input consists of vectors~$a_\ell, b_\ell \in \Field^N$ for~$\ell \in [L]$, and the goal is to compute the vector~\smash{$\sum_{\ell \in [L]} a_\ell * b_\ell$}. By the Baur--Strassen theorem (see \cref{sec:derivatives}), it suffices to give an algebraic algorithm that, given an additional vector~$c \in \Field^{2N - 1}$, computes the single number
\begin{equation*}
  T = \sum_{\ell \in [L]} \, \sum_{x + y = z} a_\ell[x] \cdot b_\ell[y] \cdot c[z] = \sum_z \parens[\Big]{\sum_{\ell \in [L]} a_\ell * b_\ell}[z] \cdot c[z].
\end{equation*}
This is a trilinear form in the vectors~$a_\ell$,~$b_\ell$ and~$c$, and the sum of convolutions is the vector of the coefficients of~$c$.

Naively, we compute~$T$ by computing the~$L$ convolutions one by one by the Fast Fourier Transform. This takes time~$O(N L \log N)$, which in general is optimal up to the logarithmic factor, as the input consists of more than~$2 N L$ numbers. We therefore consider the problem for sparse vectors: The vectors~$a_\ell$ and~$b_\ell$ are given in \emph{sparse representation}, i.e., as lists of the nonzero entries~$a_\ell[x]$ and~$b_\ell[x]$ together with their positions~$(\ell, x)$, and we call the total length~$t$ of these lists their \emph{sparsity}. In intermediate lists we retain and count every generated index, even if its contributions cancel. The vector~$c$ is given as an array of~$2N - 1$ entries. Throughout this section,~$\tilde O$ hides factors that are polylogarithmic in~$N$.

\begin{theorem} \label{thm:form}
For every constant~$\delta > 0$ there is a constant~$\epsilon > 0$ such that the following holds. Let~$a_\ell, b_\ell \in \Field^N$ for~$\ell \in [L]$ be vectors with total sparsity~$t$, and let~$c \in \Field^{2N - 1}$. Then~$T$ can be computed in time
\begin{equation*}
  \tilde O\parens[\big]{(t + N) \cdot N^\delta + N^{1 - \epsilon} \cdot L}.
\end{equation*}
Here we assume that~$\Field$ is a field of characteristic zero or larger than~$N$, and that field operations take unit time.
\end{theorem}

To appreciate this bound, note that the first term is almost linear in the size~$t + N$ of the input, and that the second term improves upon the naive algorithm by a factor that is polynomial in~$N$. Hence, we improve upon the naive algorithm by a polynomial factor whenever~\mbox{$L \geq N^{\Omega(1)}$} and the input is sufficiently sparse.

The proof has two steps. In \cref{sec:group} we consider a variant of the problem in which positions are added in the group~\smash{$\Int_p^d$} instead of the integers, and we give an algorithm for this variant based on \cref{lem:decomposition}. In \cref{sec:integers} we show how to simulate the addition of integers in the group~\smash{$\Int_p^d$}, and prove \cref{thm:form}. Finally, in \cref{sec:derivatives} we derive the algorithm for computing the full sum of sparse convolutions, and for yet another rotated version of this problem in which the dense vector is part of the input.

\subsection{Convolutions over \texorpdfstring{$\Int_p^d$}{the Group}} \label{sec:group}
We first solve a variant of the problem in which positions are added in the group~\smash{$\Int_p^d$} instead of the integers, that is, coordinate by coordinate modulo~$p$. Here,~$p \geq 2$ is an arbitrary constant. We identify the group~\smash{$\Int_p^d$} with the set~$[p]^d$, and we write~$N = p^d$ for its size. The input consists of vectors~\smash{$a_\ell, b_\ell \in \Field^{[p]^d}$} for~$\ell \in [L]$, again in sparse representation with sparsity~$t$, and of a vector~\smash{$c \in \Field^{[p]^d}$} that is given as an array of~$N$ entries. The goal is to compute the trilinear form
\begin{equation*}
  T = \sum_{\ell \in [L]} \, \sum_{\substack{x, y, z \in \Int_p^d\\x + y = z}} a_\ell[x] \cdot b_\ell[y] \cdot c[z].
\end{equation*}

\begin{theorem} \label{thm:group}
For every constant~$p \geq 2$ there is a constant~$\epsilon > 0$ such that, for vectors indexed by~\smash{$\Int_p^d$} with total sparsity~$t$, we can compute the number~$T$ in time
\begin{equation*}
  \tilde O\parens[\big]{(t + N) \cdot 2^{O(d)} + N^{1 - \epsilon} \cdot L},
\end{equation*}
where the constant hidden in~$2^{O(d)}$ does not depend on~$p$. Here we assume that~$\Field$ is a field in which~$p$ is invertible, and that field operations take unit time.
\end{theorem}

\begin{proof}[Proof of \cref{thm:group}]
Let~\mbox{$k \geq 2$} be a sufficiently large constant that we choose at the end of the proof. We may assume that~$k$ divides~$d$: otherwise, we fix the first~$d \bmod k$ coordinates of~$x$ and of~$y$ in all possible ways, which splits~$T$ into~$O(1)$ sums of the same form over the remaining coordinates. So let~\mbox{$d = k m$}. We split the~$d$ coordinates into~$k$ \emph{blocks} of~$m$ coordinates each, and we let~$q = p^m$, so that~$N = q^k$. We write each index~$f \in [p]^d$ as~$f = (f_1, \dots, f_k)$ with~$f_i \in [p]^m$.

We may assume that~$\Field$ contains a primitive $p$-th root of unity~$\omega$. Otherwise, we work in~$\Field(\omega)$, representing elements by polynomials modulo the minimal polynomial of~$\omega$ over~$\Field$. Its coefficients are constants depending only on~$\Field$ and~$p$. Since its degree is at most~$p$, each operation in~$\Field(\omega)$ takes~$O(1)$ operations in~$\Field$. Recall the Fourier matrix~$F_p$ from \cref{sec:fourier}, and let~\smash{$F = F_p^{\otimes m}$}. This matrix is the Fourier transform of a single block, and~\smash{$F^{\otimes k} = F_p^{\otimes d}$} is the Fourier transform of the whole group.

The idea is to compute~$T$ in the Fourier domain. By \cref{fact:fourier}, applied to each~$\ell$, we have
\begin{equation} \label{eq:goal}
  T = \frac{1}{N} \sum_{f \in [p]^d} \, \sum_{\ell \in [L]} (F^{\otimes k} a_\ell)[f] \cdot (F^{\otimes k} b_\ell)[f] \cdot (F^{\otimes k} c)[-f].
\end{equation}
The Fourier transform of~$c$ takes time~$O(N \log N)$ by the Fast Fourier Transform. However, we cannot afford to compute the Fourier transforms of the vectors~$a_\ell$ and~$b_\ell$ explicitly, as these are~$2 L$ vectors of length~$N$. Instead, we write each of them as a sum of parts that we can represent more succinctly.

By \cref{lem:decomposition}, we can write the Fourier transform of a block as~\mbox{$F = S + UV$}, where~$S$ is a~\mbox{$q \times q$} matrix,~$U$ has~$r$ columns and~$V$ has~$r$ rows. Let~$s$ denote the maximum number of nonzero entries in a row or column of~$S$. Think of~$s$ as very small and of~$r$ as slightly smaller than~$q$, so that~$S$ is sparse and~$UV$ has low rank; we will only need the precise bounds at the end of the proof. Based on this, we express the Fourier transform of the whole group as a sum of Kronecker products. We define the matrices
\begin{equation*}
  X_0 = S^{\otimes k}
  \qquad\text{and}\qquad
  X_i = F^{\otimes (i - 1)} \otimes UV \otimes S^{\otimes (k - i)}
  \quad\text{for~$i \in \set{1, \dots, k}$.}
\end{equation*}
Then
\begin{equation} \label{eq:telescope}
  F^{\otimes k} = \sum_{i = 0}^k X_i.
\end{equation}
Indeed, since~$UV = F - S$ we have \smash{$X_i = F^{\otimes i} \otimes S^{\otimes (k - i)} - F^{\otimes (i - 1)} \otimes S^{\otimes (k - i + 1)}$} for all~$i \geq 1$, and so the sum~$X_1 + \dots + X_k$ telescopes to~$F^{\otimes k} - X_0$.

The matrix~$X_0$ is sparse, as each of its columns has at most~$s^k$ nonzero entries, and it is therefore cheap to apply. For~$i \geq 1$, the matrix~$X_i$ is not sparse, but it contains the low-rank factor~$UV$. Hence, it is the product~$X_i = U_i V_i$ of the two matrices
\begin{equation*}
  U_i = I^{\otimes (i - 1)} \otimes U \otimes I^{\otimes (k - i)}
  \qquad\text{and}\qquad
  V_i = F^{\otimes (i - 1)} \otimes V \otimes S^{\otimes (k - i)},
\end{equation*}
where~$I$ is the~$q \times q$ identity matrix. As described in the overview, the idea is to apply only~$V_i$, and to postpone~$U_i$ for as long as possible. For a vector~\smash{$a \in \Field^{[p]^d}$}, we call~$X_0 \, a$ the \emph{sparse part} of~$a$, and we call~$V_i \, a$ the \emph{$i$-th compressed part} of~$a$. The entries of the~$i$-th compressed part are indexed by tuples $(f_1, \dots, f_{i - 1}, \lambda, f_{i + 1}, \dots, f_k)$ in which the~$i$-th block is replaced by a number~$\lambda \in [r]$. Thus, a compressed part has only~$N r / q$ entries, and is correspondingly cheaper to compute than the vector~$X_i \, a = U_i V_i \, a$. It still determines this vector via
\begin{equation} \label{eq:recover}
  (X_i \, a)[f] = \sum_{\lambda \in [r]} U[f_i, \lambda] \cdot (V_i \, a)[f_1, \dots, f_{i - 1}, \lambda, f_{i + 1}, \dots, f_k].
\end{equation}

\begin{algorithm}[t]
\caption{The algorithm of \cref{thm:group}.} \label{alg:group}
\begin{algorithmic}[1]
\State Compute the matrices~$S$,~$U$ and~$V$ with~$F = S + UV$ \Comment{\cref{lem:decomposition}}
\State Compute the sparse parts~$X_0 \, a_\ell$ and~$X_0 \, b_\ell$ for all~$\ell$ \Comment{\cref{claim:sparse}}
\State Compute the compressed parts~$V_i \, a_\ell$ and~$V_i \, b_\ell$ for all~$\ell$ and all~$i \in \set{1, \dots, k}$ \Comment{\cref{claim:compressed}}
\State Compute the Fourier transform~$F^{\otimes k} c$
\State $T \gets 0$
\ForEach{$i, j \in \set{0, \dots, k}$}
  \State $T \gets T + \frac{1}{N} \sum_{f, \ell} (X_i \, a_\ell)[f] \cdot (X_j \, b_\ell)[f] \cdot (F^{\otimes k} c)[-f]$ \Comment{\cref{claim:sparse-pairs,claim:pairs}}
\EndForEach
\State \Return~$T$
\end{algorithmic}
\end{algorithm}

\proofparagraph{The Algorithm}
By \cref{eq:telescope}, the Fourier transform of a vector~$a$ is the sum of the vectors~$X_0 \, a, \dots, X_k \, a$. The algorithm represents the first one explicitly by the sparse part, and the others implicitly by the compressed parts. In terms of these vectors, \cref{eq:goal} reads
\begin{equation} \label{eq:pairs}
  T = \frac{1}{N} \sum_{i, j = 0}^k \, \sum_{f, \ell} (X_i \, a_\ell)[f] \cdot (X_j \, b_\ell)[f] \cdot (F^{\otimes k} c)[-f].
\end{equation}
The algorithm evaluates this formula; see \cref{alg:group}. It first computes the sparse part and the compressed parts of all vectors~$a_\ell$ and~$b_\ell$, and the Fourier transform of~$c$. Then, for each pair~$i, j$, it computes the inner sum of \cref{eq:pairs} directly from these parts, without writing down the vectors~$X_i \, a_\ell$ and~$X_j \, b_\ell$. The algorithm is correct by \cref{eq:pairs}.

It remains to implement these steps efficiently, which is the content of the following four claims. \cref{claim:sparse,claim:compressed} compute the sparse and the compressed parts; this is cheap as~$X_0$ is a sparse matrix and as the compressed parts are short. \cref{claim:sparse-pairs} covers the pairs with~$i = 0$ or~$j = 0$: one of the two vectors is then sparse, so it suffices to evaluate the other one at only a few entries. \cref{claim:pairs} covers the pairs of two compressed parts, and is the heart of the algorithm: here the sum over~$\ell$ turns into many small rectangular matrix products, and the postponed matrix~$U$ is only applied to their results. Recall that the lists for~$a_\ell$ and~$b_\ell$ have~$t$ entries in total.

\begin{claim}[Sparse Parts] \label{claim:sparse}
The sparse parts of the vectors~$a_\ell$ and~$b_\ell$ have at most~$t \cdot s^k$ nonzero entries in total, and we can compute them in time~\smash{$\tilde O(t \cdot s^k)$}.
\end{claim}
\begin{claimproof}
The sparse part~$X_0 \, a$ is a linear combination of the columns of~$X_0$ corresponding to the listed entries of~$a$. Each such column has at most~$s^k$ nonzero entries. For each vector, we list the resulting terms, sort them by index, and add up the terms with the same index.
\end{claimproof}

\begin{claim}[Compressed Parts] \label{claim:compressed}
We can compute the compressed parts of the vectors~$a_\ell$ and~$b_\ell$ in time~\smash{$\tilde O(t \cdot r s^k + N L \cdot r / q)$}.
\end{claim}
\begin{claimproof}
We compute each compressed part~$V_i \, a$ in two steps, according to
\begin{equation*}
  V_i = \parens[\big]{F^{\otimes (i - 1)} \otimes I_r \otimes I^{\otimes (k - i)}} \cdot \parens[\big]{I^{\otimes (i - 1)} \otimes V \otimes S^{\otimes (k - i)}},
\end{equation*}
where~$I_r$ is the~$r \times r$ identity matrix. First, we multiply~$a$ with the right matrix. Each of its columns has at most~$r s^k$ nonzero entries, so this takes time~\smash{$\tilde O(r s^k)$} per listed entry of~$a$. We store the result as an array with~$N r / q$ entries. Second, we multiply this array with the left matrix. This is a Fourier transform of the first~$i - 1$ blocks, which takes time~$O(\log N)$ per entry of the array. The claim follows since each of the~$2 L$ vectors has~$k$ compressed parts.
\end{claimproof}

In the following two claims, we assume that the Fourier transform of~$c$ and all sparse and compressed parts have already been computed.

\begin{claim}[Pairs with a Sparse Part] \label{claim:sparse-pairs}
For every~$j \in \set{0, \dots, k}$, we can compute the two numbers
\begin{equation*}
  \sum_{f, \ell} (X_0 \, a_\ell)[f] \cdot (X_j \, b_\ell)[f] \cdot (F^{\otimes k} c)[-f]
  \qquad\text{and}\qquad
  \sum_{f, \ell} (X_j \, a_\ell)[f] \cdot (X_0 \, b_\ell)[f] \cdot (F^{\otimes k} c)[-f]
\end{equation*}
in time~\smash{$\tilde O(t \cdot s^k \cdot r)$}.
\end{claim}
\begin{claimproof}
We describe how to compute the first number; the second one is symmetric. For each~$\ell$ and each index~$f$ listed for~$X_0 \, a_\ell$, we compute the single entry~$(X_j \, b_\ell)[f]$, and add the product of the two entries and of~$(F^{\otimes k} c)[-f]$ to the output. If~$j = 0$, we look up~$(X_0 \, b_\ell)[f]$ in a sorted list in time~$O(\log N)$. If~$j \geq 1$, we compute~$(X_j \, b_\ell)[f]$ from the compressed part by \cref{eq:recover} in time~$O(r)$. By \cref{claim:sparse}, there are at most~$t \cdot s^k$ such entries in total.
\end{claimproof}

\begin{claim}[Pairs of Compressed Parts] \label{claim:pairs}
For all~$i, j \in \set{1, \dots, k}$, we can compute the number
\begin{equation*}
  \sum_{f, \ell} (X_i \, a_\ell)[f] \cdot (X_j \, b_\ell)[f] \cdot (F^{\otimes k} c)[-f]
\end{equation*}
in time~\smash{$O(N / q^2 \cdot \MM(q r, L, q r) + N r^2)$}.
\end{claim}
\begin{claimproof}
Suppose first that~$i \neq j$. We partition the~$N$ indices~$f$ into~$N / q^2$ \emph{slices}, where a slice consists of the~$q^2$ indices that agree outside of the blocks~$i$ and~$j$, and we compute the sum slice by slice. So fix a slice; its indices~$f$ are determined by~$x = f_i$ and~$y = f_j$. For~$y \in [p]^m$, let~$A_y \in \Field^{r \times L}$ be the matrix whose entry~$A_y[\lambda, \ell]$ is the entry of~$V_i \, a_\ell$ at the tuple that has~$\lambda$ in block~$i$,~$y$ in block~$j$, and the values of the slice elsewhere. Symmetrically, for~$x \in [p]^m$, let~$B_x \in \Field^{r \times L}$ be the matrix whose entry~$B_x[\lambda, \ell]$ is the entry of~$V_j \, b_\ell$ at the tuple that has~$x$ in block~$i$ and~$\lambda$ in block~$j$. Let~$u_x$ denote the row~$x$ of~$U$. Then \cref{eq:recover} states that $(X_i \, a_\ell)[f] = (u_x A_y)[\ell]$ and~$(X_j \, b_\ell)[f] = (u_y B_x)[\ell]$. Hence, the terms of the index~$f$ sum to
\begin{equation*}
  \sum_{\ell \in [L]} (u_x A_y)[\ell] \cdot (u_y B_x)[\ell] \cdot (F^{\otimes k} c)[-f] = u_x \, (A_y B_x^T) \, u_y^T \cdot (F^{\otimes k} c)[-f].
\end{equation*}
We obtain all~$q^2$ matrices~$A_y B_x^T$ from the single product~$A B^T$, where~$A$ and~$B$ are the~$q r \times L$ matrices that we obtain by stacking the matrices~$A_y$ and the matrices~$B_x$, respectively. This takes time~$\MM(q r, L, q r)$ per slice. Afterwards, we compute the terms of each index in time~$O(r^2)$.

The case~$i = j$ is similar. Now a slice consists of the~$q$ indices that agree outside of block~$i$, the entries of~$V_i \, a_\ell$ and~$V_i \, b_\ell$ that belong to the slice form two matrices~\mbox{$A, B \in \Field^{r \times L}$}, and the terms of the index~$f$ sum to~\smash{$u_x \, (A B^T) \, u_x^T \cdot (F^{\otimes k} c)[-f]$} for~$x = f_i$. We group the~$N / q$ slices into groups of size~$q$, and stack the matrices of each group. Then one product of a~$q r \times L$ matrix with an~$L \times q r$ matrix per group contains all the products~$A B^T$ that we need.
\end{claimproof}

\proofparagraph{Running Time}
Computing all sparse and compressed parts takes time~\smash{$\tilde O(t \cdot r s^k + N L \cdot r / q)$} by \cref{claim:sparse,claim:compressed}. Each pair with~$i = 0$ or~$j = 0$ takes time~\smash{$\tilde O(t \cdot s^k \cdot r)$} by \cref{claim:sparse-pairs}, and each other pair takes time \smash{$O(N / q^2 \cdot \MM(q r, L, q r) + N r^2)$} by \cref{claim:pairs}. Finally, computing the matrices~$S$,~$U$ and~$V$ takes time~$O(q^3)$ by \cref{lem:decomposition}, and the Fourier transform of~$c$ takes time~$O(N \log N)$. As there are only~$(k + 1)^2 = O(1)$ pairs, the total time is
\begin{equation} \label{eq:total}
  \tilde O\parens[\big]{t \cdot s^k \cdot r + N L \cdot r / q + N / q^2 \cdot \MM(q r, L, q r) + N r^2 + q^3}.
\end{equation}
By \cref{lem:decomposition} we have~\mbox{$s \leq 2^{O(m)}$}, where the hidden constant does not depend on~$p$, and~\mbox{$r \leq q^{1 - \rho}$} for a constant~$\rho > 0$ depending on $p$. Let~$\kappa$ be as in \cref{fact:rect-mm} for~$\rho / 4$. By splitting the long side into pieces of length~$(q r)^\kappa \leq q^{2 \kappa}$, each matrix product takes time~\mbox{$O((L + q^{2 \kappa}) \cdot (q r)^{1 + \rho / 4})$}, and the total time becomes
\begin{equation*}
  \tilde O\parens[\big]{t \cdot 2^{O(d)} \cdot q + N \cdot q^{2 \kappa} + N L \cdot q^{-\rho / 2}}.
\end{equation*}
Finally, let~$k = \ceil{2 \kappa \log_2 p}$. Then~$q^{2 \kappa} \leq 2^d$, and the time is as claimed for~$\epsilon = \rho / (2 k)$.
\end{proof}

\subsection{Integer Convolutions} \label{sec:integers}
It remains to prove \cref{thm:form}, in which positions are added as integers, whereas the algorithm from \cref{sec:group} adds positions in the group~\smash{$\Int_p^d$}, that is, digit by digit and without carries. Writing the positions in base~$p / 2$ would avoid all carries, but for vectors of length~$N$ it leads to a group of size~$N^{1 + 1 / \log_2(p / 2)}$, and this loss in the exponent is much larger than the gain~$\epsilon$ in \cref{thm:group}. Instead, we keep the base~$p$ and simulate the carries.

Let~$p \geq 2$ be a constant to be chosen later, and let~$d$ be the smallest integer with~\mbox{$p^d \geq 2N$}.
Since~$d = O(\log N)$, we may assume that~$\max\{p,2d\} \leq N$. Otherwise~$N$ is bounded and we evaluate~$T$ directly. We say that a vector~$u \in \Int^d$ \emph{represents} the integer~\smash{$\sum_i u_i \, p^{i - 1}$}, and we write~$\phi(x)$ for the vector in~$[p]^d$ that represents an integer~$x \in [p^d]$. A \emph{carry vector} is a vector~$\gamma = (\gamma_1, \dots, \gamma_{d - 1})$ of nonnegative integers with~$|\gamma| \leq 2d$, and we write~$\hat \gamma \in \Int^d$ for the vector with digits~\mbox{$\hat \gamma_i = \gamma_{i - 1} - p \, \gamma_i$}, where~$\gamma_0 = \gamma_d = 0$. Informally,~$\gamma$ carries~$\gamma_i$ times from position~$i$ to position~$i + 1$, which turns a vector~$u$ into~$u + \hat \gamma$. This vector represents the same integer as~$u$, and its digit sum is~\mbox{$|u + \hat \gamma| = |u| - (p - 1) \cdot |\gamma|$}. We say that~$\gamma$ is \emph{compatible} with~$u$ if every digit of~$u + \hat \gamma$ is divisible by~$p$ and~\mbox{$|u + \hat \gamma| = 0$}.

For positions~$x$,~$y$ and~$z$, the vector~$w = \phi(x) + \phi(y) - \phi(z)$ represents~$x + y - z$, so~$x + y = z$ if and only if carries can turn~$w$ into zero, and as~$|w| \leq 2d (p - 1)$, this takes at most~$2d$ carries. But the encoding of~$x$ cannot depend on~$y$ and~$z$. We therefore perform carries on each of the three summands separately, in all possible ways, and give each carry vector a weight such that in total only the correct carries on~$w$ survive. Unlike in an ordinary addition, where each position receives at most one carry, the entries of a carry vector can be much larger than~$1$. Such carry vectors are never correct, but we need them: the incorrect carries only cancel when we sum over all ways to split a carry vector among the three summands. The following lemma provides such weights:

\begin{lemma} \label{lem:carries}
For all vectors~$u \in \Int^d$ and all carry vectors~$\gamma$, there are weights~$\operatorname{wt}(u, \gamma) \in \Field$ (each computable in time $O(d)$) with the following two properties:
\begin{itemize}
  \item $\operatorname{wt}(u + v, \gamma) = \sum_{\alpha + \beta = \gamma} \operatorname{wt}(u, \alpha) \cdot \operatorname{wt}(v, \beta)$, for vectors~$u, v \in \Int^d$ and carry vectors~$\alpha, \beta, \gamma$.
  \item Let~$w = \phi(x) + \phi(y) - \phi(z)$ for integers~$x, y, z \in [p^d]$. Then $\sum_\gamma \operatorname{wt}(w, \gamma) = [x + y = z]$, where the sum is over all carry vectors~$\gamma$ that are compatible with~$w$.
\end{itemize}
\end{lemma}
\begin{proof}
We define
\begin{equation*}
  \operatorname{wt}(u, \gamma) = \prod_{i = 1}^{d - 1} \binom{(u_i + \gamma_{i - 1}) p^{-1}}{\gamma_i},
\end{equation*}
where
\begin{equation*}
  \binom{x}{j} = \frac{x (x - 1) \cdots (x - j + 1)}{j!}
\end{equation*}
is the binomial coefficient of an arbitrary field element~$x \in \Field$, and where again~$\gamma_0 = 0$. As~$p$ and~$2d$ are at most~$N$, both~$p$ and~$(2d)!$ are invertible in~$\Field$. This suffices to define the weights and to apply \cref{thm:group} at size~$p^d$. Each position~$i < d$ contributes one factor to the weight. This factor depends on the number~$\gamma_i$ of carries at this position, and on the value~$u_i + \gamma_{i - 1}$ that the digit at this position has after the carries at the lower positions.

For the first item, recall Vandermonde's identity~\smash{$\binom{x + y}{j} = \sum_{h = 0}^{j} \binom{x}{h} \binom{y}{j - h}$} (for arbitrary $x, y \in \Field$):
\begin{align*}
  \sum_{\alpha + \beta = \gamma} \operatorname{wt}(u, \alpha) \cdot \operatorname{wt}(v, \beta)
  &= \sum_{\alpha + \beta = \gamma} \, \prod_{i = 1}^{d - 1} \binom{(u_i + \alpha_{i - 1}) p^{-1}}{\alpha_i} \binom{(v_i + \beta_{i - 1}) p^{-1}}{\beta_i} \\
  &= \prod_{i = 1}^{d - 1} \binom{(u_i + v_i + \gamma_{i - 1}) p^{-1}}{\gamma_i} \\
  &= \operatorname{wt}(u + v, \gamma).
\end{align*}

For the second item, recall that~$w$ represents~$x + y - z$, and note that its digits are larger than~$-p$ and that~$|w| \leq 2d (p - 1)$. Consider a carry vector~$\gamma$ that is compatible with~$w$, and a position~$i$. After the carries at the lower positions, the digit at this position has the value~$w_i + \gamma_{i - 1}$. This value is larger than~$-p$, and it is divisible by~$p$ since the final digit~$w_i + \gamma_{i - 1} - p \, \gamma_i$ is. So~\mbox{$w_i + \gamma_{i - 1} = m_i \, p$} for an integer~$m_i \geq 0$, the final digit is~$(m_i - \gamma_i) \, p$, and
\begin{equation*}
  \operatorname{wt}(w, \gamma) = \prod_{i = 1}^{d - 1} \binom{m_i}{\gamma_i}
\end{equation*}
is a product of ordinary binomial coefficients. If this weight is nonzero, then~$\gamma_i \leq m_i$ at every position~$i < d$, and the same holds at the last position as~$\gamma_d = 0$. So all final digits are nonnegative, and as they sum to zero, they are all zero, that is,~$w + \hat \gamma = 0$. In this case~$\gamma_i = m_i$ at every position, and the weight of~$\gamma$ is~$1$. Hence, the sum in the second item is the number of carry vectors~$\gamma$ with~$w + \hat \gamma = 0$.

There is at most one such carry vector, as the equation~$w + \hat \gamma = 0$ determines~$\gamma_1, \dots, \gamma_{d - 1}$ one after the other, and there is none unless~$x + y = z$, as carries do not change the represented integer. Conversely, if~$x + y = z$, we choose~$\gamma_1, \dots, \gamma_{d - 1}$ in this order: when we choose~$\gamma_i$, all lower digits are zero and the vector still represents zero, so the digit at position~$i$ is divisible by~$p$. As it is larger than~$-p$, it is a nonnegative multiple of~$p$, and~$\gamma_i$ carries reduce it to zero. In the end the last digit is zero as well, and these are~\mbox{$|w| / (p - 1) \leq 2d$} carries in total, so~$\gamma$ is a carry vector.
\end{proof}

\begin{proof}[Proof of \cref{thm:form}]
We encode an integer~$x$ by performing carries on its digits in all possible ways, and by recording the digits modulo~$p$ of each result, separately for each digit sum~$s$. Formally, with the weights from \cref{lem:carries}, let~$e_{x, s}$ denote the vector that is indexed by the group~\smash{$\Int_p^d$} and has the entries
\begin{equation*}
  e_{x, s}[g] = \sum_\gamma \operatorname{wt}(\phi(x), \gamma),
\end{equation*}
where the sum is over all carry vectors~$\gamma$ for which~$\phi(x) + \hat \gamma$ has the digits~$g$ modulo~$p$ and the digit sum~$s$. Here we also allow negative integers~$x > -p^d$, for which we let~$\phi(x) = -\phi(-x)$. There are~\smash{$\binom{3d - 1}{d - 1} \leq 8^d$} carry vectors, so for each~$x$ the vectors~$e_{x, s}$ have at most~$8^d$ listed entries in total, and we can compute them in time~\smash{$\tilde O(8^d)$}. Moreover,~$e_{x, s}$ is zero unless~$|s| \leq 3dp$.

These encodings turn the addition of integers into the addition in~\smash{$\Int_p^d$}: for all positions~$x$,~$y$ and~$z$,
\begin{equation} \label{eq:identity}
  \sum_{s_1 + s_2 + s_3 = 0} \; \sum_{g_1 + g_2 + g_3 = 0} e_{x, s_1}[g_1] \cdot e_{y, s_2}[g_2] \cdot e_{-z, s_3}[g_3] = [x + y = z].
\end{equation}
To see this, let~$w = \phi(x) + \phi(y) - \phi(z)$. By definition, the left-hand side is the sum of the terms~\mbox{$\operatorname{wt}(\phi(x), \alpha) \cdot \operatorname{wt}(\phi(y), \beta) \cdot \operatorname{wt}(-\phi(z), \gamma)$} over all triples of carry vectors for which the digits of~$w + \hat \alpha + \hat \beta + \hat \gamma$ are divisible by~$p$ and sum to zero. For every such triple, the sum~$\sigma = \alpha + \beta + \gamma$ satisfies~\mbox{$|\sigma| = |w| / (p - 1) \leq 2d$}. Hence, these are exactly the triples whose sum~$\sigma$ is a carry vector that is compatible with~$w$. By the first item of \cref{lem:carries}, applied twice, the triples with the same sum~$\sigma$ contribute~$\operatorname{wt}(w, \sigma)$ in total, and the claim follows from the second item.

We encode the input accordingly: for each~$s$, let
\begin{equation*}
  a_{\ell, s} = \sum_x a_\ell[x] \cdot e_{x, s},
  \qquad
  b_{\ell, s} = \sum_y b_\ell[y] \cdot e_{y, s},
  \qquad
  c_s = \sum_z c[z] \cdot e_{-z, s}.
\end{equation*}
By \cref{eq:identity}, the number that we want to compute is
\begin{equation} \label{eq:reduction}
  T = \sum_{s_1 + s_2 + s_3 = 0} \; \sum_{\ell \in [L]} \; \sum_{g_1 + g_2 + g_3 = 0} a_{\ell, s_1}[g_1] \cdot b_{\ell, s_2}[g_2] \cdot c_{s_3}[g_3].
\end{equation}
For each of the~$O(d^2)$ triples with~$s_1+s_2+s_3=0$ and~$|s_i| \leq 3dp$, the two inner sums form an instance of \cref{thm:group} after negating the positions of the third vector.

\proofparagraph{Running Time}
We compute all encodings in time~\smash{$\tilde O((t + N) \cdot 8^d)$}, retaining all generated indices. The lists for~$a_{\ell, s}$ and~$b_{\ell, s}$ have at most~$t \cdot 8^d$ entries in total, and each list takes part in~$O(d)$ instances. Hence, by \cref{thm:group}, all instances together take time~\smash{$\tilde O((t + p^d) \cdot 2^{O(d)} + (p^d)^{1 - \epsilon} \cdot L)$}, where the factor~$8^d$ is absorbed by~$2^{O(d)}$. The constant hidden in~$2^{O(d)}$ does not depend on~$p$, so we can choose~$p$ so large that~\mbox{$2^{O(d)} \leq (p^d)^\delta$}. As~$p^d < 2 p N$, the total time is then as claimed, where~$\epsilon$ is the constant from \cref{thm:group} for this~$p$.
\end{proof}

\subsection{Sum of Convolutions and Rotated Versions} \label{sec:derivatives}
In the previous two subsections we have designed an algorithm to evaluate the trilinear form~$T$. Crucially, the algorithm is algebraic in the nonzero inputs $a_\ell[x], b_\ell[y], c[z]$ (the sequence of arithmetic operations depends only on~$N$,~$L$ and the listed input positions). In this subsection we explain how we can also read off the full sum of convolutions based on the Baur--Strassen theorem~\cite{BaurS83}:

\thmsum*
\begin{proof}
The entry~$z$ of the output is the coefficient of~$c[z]$ in~$T$, that is, the partial derivative of~$T$ with respect to~$c[z]$. We apply \cref{fact:derivatives} to the algorithm from \cref{thm:form}.
\end{proof}

The coefficients of the other inputs are entries of convolutions as well: the coefficient of~$b_\ell[y]$ is~\smash{$\sum_x a_\ell[x] \cdot c[x + y]$}, which, up to reversing the order of the entries, is one entry of the convolution of~$a_\ell$ with~$c$. So in this rotated version of the problem the dense vector is part of the input, and we compute few entries of each convolution.

\begin{corollary}[Rotated Version] \label{cor:rotated}
For every constant~$\delta > 0$ there is a constant~$\epsilon > 0$ such that the following holds. Let~$a_\ell \in \Field^N$ for~$\ell \in [L]$ be vectors with total sparsity at most~$t$, let~$b \in \Field^N$, and let~\mbox{$C_\ell \subseteq [2N - 1]$} for~$\ell \in [L]$ be sets of query positions of total size at most~$t$. Then the entries~\mbox{$(a_\ell * b)[k]$} for all~$\ell \in [L]$ and all~$k \in C_\ell$ can be computed in time
\begin{equation*}
  \tilde O\parens[\big]{(t + N) \cdot N^\delta + N^{1 - \epsilon} \cdot L}.
\end{equation*}
Here we assume that~$\Field$ is a field of characteristic zero or larger than~$N$, and that field operations take unit time.
\end{corollary}
\begin{proof}
Let~$M = 2N - 1$, and let~$b' \in \Field^{2M - 1}$ be the reversed vector with entries~\mbox{$b'[z] = b[M - 1 - z]$}, where~$b$ is zero outside of~$[N]$. Further, let~$c_\ell \in \Field^M$ be the indicator vector of the positions~\mbox{$M - 1 - k$} for~$k \in C_\ell$. We regard each vector~$a_\ell$ as a vector of length~$M$, and consider the number
\begin{equation*}
  T = \sum_{\ell \in [L]} \, \sum_{x + y = z} a_\ell[x] \cdot c_\ell[y] \cdot b'[z]
\end{equation*}
from \cref{thm:form} for the vectors~$a_\ell$,~$c_\ell$ and~$b'$. For~$y = M - 1 - k$, the partial derivative of~$T$ with respect to the entry~$c_\ell[y]$ is
\begin{equation*}
  \sum_x a_\ell[x] \cdot b'[x + y] = \sum_x a_\ell[x] \cdot b[k - x] = (a_\ell * b)[k].
\end{equation*}
With~$p$ as in \cref{sec:integers} and~$d = \ceil{\log_p(2M)}$, we still have~$\max\{p,2d\} \leq N$ for sufficiently large~$N$, so the proof of \cref{thm:form} applies. For bounded~$N$ we evaluate~$T$ directly.
Since~$M < 2N$ and the sparsity is at most~$2t$, \cref{fact:derivatives} gives the partial derivatives with respect to the nonzero entries of the vectors~$c_\ell$ in the claimed time.
\end{proof}

\section{Applications} \label{sec:applications}
In this section we derive consequences of \cref{thm:sum} for Text-to-Pattern Hamming Distances, for its $k$-bounded variant,
and for the Min-Max Convolution problem.

\subsection{Text-to-Pattern Hamming Distances} \label{sec:hamming}
\thmhamming*
\begin{proof}
Instead of the distances we count the matches, i.e., we compute for every shift~$0 \leq i \leq m$ the number~$M[i]$ of positions~$j \in [m]$ with~$T[i + j] = P[j]$; the Hamming distance at this shift is then~$m - M[i]$. Let~$\epsilon' \leq 1/2$ be the constant from \cref{thm:sum} for~$\delta = 1/4$, and let~\smash{$\tau = n^{1/2 - \epsilon'/2}$}. We call a symbol \emph{light} if it occurs at most~$\tau$ times in the pattern, and \emph{heavy} otherwise, and we count the matches separately for the two types of symbols.

For the light symbols we enumerate all matches: After sorting the positions of the pattern by their symbols, we list for each position~$x$ of the text with a light symbol~$T[x]$ the at most~$\tau$ positions~$j$ with~$P[j] = T[x]$, and increment~$M[x - j]$ if~$0 \leq x - j \leq m$. This takes time~$O(n \log n + n \tau)$.

There are at most~$n / \tau$ heavy symbols, say~$\sigma_1, \dots, \sigma_L$. For each heavy symbol~$\sigma_\ell$ let~$a_\ell$ and~$b_\ell$ be the vectors of length~$n$ that indicate its occurrences in the text and in the reversed pattern, respectively. That is, $a_\ell[x] = 1$ if~$T[x] = \sigma_\ell$, and~$b_\ell[y] = 1$ if~$y < m$ and~$P[m - 1 - y] = \sigma_\ell$, and all other entries are zero. Then~$(a_\ell * b_\ell)[i + m - 1]$ is the number of positions~$j \in [m]$ at which the text at shift~$i$ and the pattern both have the symbol~$\sigma_\ell$ (take~$x = i + j$ and~$y = m - 1 - j$), and thus it remains to compute the vector~\smash{$\sum_\ell a_\ell * b_\ell$} and to add its entry at position~$i + m - 1$ to~$M[i]$, for every shift~$i$. This is an instance of Sum of Sparse Convolutions with~$N = n$ and with sparsity~$t \leq 2n$, as each position of the text and of the pattern contributes at most one nonzero entry. As~$L \leq n / \tau = n^{1/2 + \epsilon'/2}$, \cref{thm:sum} solves this instance in time
\begin{equation*}
  \tilde O\parens[\big]{n^{1 + \delta} + n^{1 - \epsilon'} \cdot L} = \tilde O\parens[\big]{n^{5/4} + n^{3/2 - \epsilon'/2}}.
\end{equation*}
The light symbols take time~$O(n \log n + n \tau) = \tilde O(n^{3/2 - \epsilon'/2})$ as well, and thus the theorem holds for~$\epsilon = \epsilon'/3$.
\end{proof}

\subsection{\texorpdfstring{$k$}{k}-Bounded Distances} \label{sec:hamming-bounded}
In the \emph{$k$-bounded} variant of the problem we are additionally given a threshold~$k \leq m$, and for every shift the goal is to compute the Hamming distance if it is at most~$k$, and to report that it exceeds~$k$ otherwise.

Gawrychowski and Uzna\'nski~\cite{GawrychowskiU18} solved this problem deterministically in time~\smash{$\tilde O(n + k \sqrt n)$}.
Chan, Golan, Kociumaka, Kopelowitz and Porat~\cite{ChanGKKP20} improved the logarithmic factors with a Monte Carlo algorithm, and Chan et al.~\cite[Theorem~1.5]{Chan0WX23} removed them: their Monte Carlo algorithm runs in expected time~\smash{$O(n + k \sqrt n)$} and returns correct answers with high probability.

\begin{theorem}[$k$-Bounded Distances] \label{thm:bounded-distances}
For every constant~$\delta > 0$ there is a constant~$\gamma > 0$ such that~$k$-bounded Text-to-Pattern Hamming Distances can be solved deterministically on instances with~$n = 2m$ in time
\begin{equation*}
  \tilde O\parens[\big]{n^{1 + \delta} + n^{1/2 - \gamma} \cdot k}.
\end{equation*}
\end{theorem}

\begin{proof}
By~\cite[Theorem~10]{GawrychowskiU18}, we can reduce the problem in time~$\tilde O(n)$ to computing the Hamming distances for~$O(1)$ text-pattern pairs in which both strings have length~$O(n)$ and consist of~$O(k)$ \emph{runs} each, i.e., maximal blocks of equal symbols. Consider one such pair with text~$T$ and pattern~$P$. As in the proof of \cref{thm:hamming}, it suffices to compute the vector~\smash{$M = \sum_\sigma f_\sigma * g_\sigma$}, where~$f_\sigma$ and~$g_\sigma$ indicate the occurrences of the symbol~$\sigma$ in~$T$ and in the reverse of~$P$, respectively. Following~\cite[Lemma~11]{GawrychowskiU18}, we compute its second differences instead. For a vector~$c$, let~$\Delta c$ denote the vector with one more entry than~$c$ and with the entries~\mbox{$(\Delta c)[z] = c[z] - c[z - 1]$}, where entries outside of~$c$ count as zero. Then~$(\Delta f) * (\Delta g) = \Delta \Delta (f * g)$ for all vectors~$f$ and~$g$, and therefore
\begin{equation*}
  \Delta \Delta M = \sum_\sigma (\Delta f_\sigma) * (\Delta g_\sigma).
\end{equation*}
The vector~$\Delta f_\sigma$ has the entry~$1$ where a run of~$\sigma$ starts, the entry~$-1$ right after such a run ends, and zeros elsewhere, and the same holds for~$\Delta g_\sigma$. So all these vectors together have only~$O(k)$ nonzero entries, and we compute the sum as in the proof of \cref{thm:hamming}. Let~$\epsilon$ be the constant from \cref{thm:sum} for~$\delta$, and let~$\gamma = \epsilon / 2$ and~$h = n^{1/2 - \gamma}$. We call a symbol~$\sigma$ \emph{light} if~$\Delta g_\sigma$ has at most~$h$ nonzero entries, and \emph{heavy} otherwise. For the light symbols we evaluate the convolutions directly: for each nonzero entry of~$\Delta f_\sigma$ we go through the at most~$h$ nonzero entries of~$\Delta g_\sigma$, which takes time~$\tilde O(n + k h)$ in total. There are only~$L = O(k / h)$ heavy symbols, and their convolutions form an instance of Sum of Sparse Convolutions with vectors of length~$O(n)$ and sparsity~$O(k)$. By \cref{thm:sum}, this instance takes time
\begin{equation*}
  \tilde O\parens[\big]{n^{1 + \delta} + n^{1 - \epsilon} \cdot k / h} = \tilde O\parens[\big]{n^{1 + \delta} + n^{1/2 - \gamma} \cdot k}.
\end{equation*}
The light symbols take time~$\tilde O(n + k h) = \tilde O(n + n^{1/2 - \gamma} \cdot k)$ as well. Finally, we recover~$M$ from~$\Delta \Delta M$ by two prefix sums.
\end{proof}

\subsection{Min-Max Convolution} \label{sec:min-max-convolution}
In the \emph{Min-Max Convolution} problem we are given two vectors~$A, B \in \Int^n$, and the goal is to compute the vector~$C$ of length~$2n - 1$ with entries
\begin{equation*}
  C[z] = \min_{x + y = z} \max(A[x], B[y]).
\end{equation*}
The problem goes back to Kosaraju~\cite{Kosaraju89}, who gave an algorithm with running time~$\tilde O(n^{3/2})$ for the equivalent max-min form.

\begin{theorem}[Min-Max Convolution] \label{thm:minmax-improved}
There is a constant~$\epsilon > 0$ such that Min-Max Convolution can be solved deterministically in time~$O(n^{3/2 - \epsilon})$.
\end{theorem}

\begin{proof}
We replace the values by their ranks among the distinct values, starting at~$0$, so that they are integers with~$O(\log n)$ bits, and we proceed by recursion on the number of bits. If all values are~$0$, there is nothing to do. Otherwise, we first solve the instance in which every value~$v$ is replaced by~$\floor{v / 2}$. As this replacement is monotone, the output of this instance has the entries~$\floor{C[z] / 2}$. Hence, we know for every position~$z$ an even number~$T[z]$ with~$C[z] \in \set{T[z], T[z] + 1}$, and it remains to decide whether there are positions~$x$ and~$y$ with~$x + y = z$ and~$\max(A[x], B[y]) = T[z]$. We test whether there are such positions with~$A[x] = T[z]$ and~$B[y] \leq T[z]$, and repeat with~$A$ and~$B$ interchanged.

The case~$B[y] = T[z]$ is an instance of \emph{Monochromatic Convolution}, in which we are given three vectors~$A$,~$B$ and~$T$, and the goal is to decide for every position~$z$ whether there are positions~$x$ and~$y$ with~$x + y = z$ and~$A[x] = B[y] = T[z]$. By~\cite[Theorem~8]{LincolnPW20} and~\cite{AlmanW26}, this problem can be solved in time~$O(n^{3/2 - 4\delta})$ for some constant~$0 < \delta < 1/8$.
The algorithm is deterministic, since the reduction from All-Numbers 3SUM to 3SUM can be made deterministic~\cite{FKP24}, as also noted in~\cite[p.~10]{AlmanW26}.

Let~$\epsilon'$ be the constant from \cref{cor:rotated} for this~$\delta$, and let~$\gamma = \min(\delta, \epsilon'/2)$,~$\tau = n^{1/2 - \gamma}$ and~$h = \ceil{n^{3\delta}}$. We call a value \emph{light} if it occurs at most~$\tau$ times in~$A$, and \emph{heavy} otherwise. For every position~$z$ for which~$T[z]$ is light, we go through the at most~$\tau$ positions~$x$ with~$A[x] = T[z]$ and check whether~$B[z - x] \leq T[z]$. This takes time~$O(n \tau)$ in total.

It remains to test~$B[y] < T[z]$ for the positions~$z$ for which~$T[z]$ is heavy. We consider in turn each possible highest bit at which the two values differ; this bit must be~$0$ in~$B[y]$ and~$1$ in~$T[z]$. We group the heavy values that have a~$1$ at this bit by their higher bits. For a group~$G$, let~$Y_G$ be the set of positions~$y$ for which~$B[y]$ has the same higher bits as the values in~$G$ and a~$0$ at the chosen bit. The sets~$Y_G$ are disjoint, and it remains to decide for every group~$G$ and every position~$z$ with~$T[z] \in G$ whether there are positions~$x$ and~$y$ with~$x + y = z$,~$A[x] = T[z]$ and~$y \in Y_G$.

We handle all groups of size at most~$h$ together, by~$h$ instances of Monochromatic Convolution. In the~$j$-th instance we replace~$B$ by the following vector~$B'$: for each such group~$G$ with at least~$j$ values, we take its~$j$-th value~$v$ and set~$B'[y] = v$ for all~$y \in Y_G$, and we set all other entries of~$B'$ to a fresh value. For a position~$z$ with~$T[z] = v$, we then have~$A[x] = B'[y] = T[z]$ if and only if~$A[x] = v$ and~$y \in Y_G$.

For each group~$G$ of size greater than~$h$, let~$b$ be the indicator vector of~$Y_G$ and, for each value~$v \in G$, let~$a_v$ be the indicator vector of the positions~$x$ with~$A[x] = v$. For a position~$z$ with~$T[z] = v$, the number of pairs that we look for is~$(a_v * b)[z]$. By \cref{cor:rotated} with~$t = 2n$, we compute these entries for all~$v \in G$ in time~$\tilde O(n^{1 + \delta} + n^{1 - \epsilon'} \cdot \abs{G})$, as the vectors~$a_v$ have at most~$n$ nonzero entries in total and there are fewer than~$2n$ query positions.

As there are at most~$n / \tau$ heavy values, each bit has at most~$n / (\tau h)$ groups of size greater than~$h$, and the sizes of these groups sum to at most~$n / \tau$. Over all bits and all levels of the recursion, the total time is therefore
\begin{equation*}
  \tilde O\parens*{n \tau + h \cdot n^{3/2 - 4\delta} + \frac{n}{\tau h} \cdot n^{1 + \delta} + \frac{n}{\tau} \cdot n^{1 - \epsilon'}} = \tilde O(n^{3/2 - \gamma}),
\end{equation*}
as~$\gamma \leq \delta$ and~$2 \gamma \leq \epsilon'$. Hence, the theorem holds for~$\epsilon = \gamma / 2$.
\end{proof}

\bibliographystyle{alphaurl}
\bibliography{main}

\appendix
\section{Non-Rigidity of Kronecker Products} \label{sec:non-rigidity-proof}
Here we give a simple and self-contained proof of \cref{lem:decomposition}, in the same spirit as the proofs of Alman~\cite{Alman21} and Kivva~\cite{Kivva21}.

\lemdecomposition*

\begin{proof}[Proof of \cref{lem:decomposition}]
Recall that Gaussian elimination with row swaps factors every square matrix, even a singular one, into triangular matrices: for each~$i$ there are a permutation matrix~$P_i$, a lower triangular matrix~$L_i$ and an upper triangular matrix~$R_i$ such that~$P_i A_i = L_i R_i$. We may assume that all matrices~$P_i$ are identity matrices. Indeed, we have
\begin{equation*}
  (P_1 A_1) \otimes \dots \otimes (P_d A_d) = (P_1 \otimes \dots \otimes P_d)(A_1 \otimes \dots \otimes A_d),
\end{equation*}
and~$P_1 \otimes \dots \otimes P_d$ is again a permutation matrix. So a decomposition~$S + UV$ for the matrices~$P_i A_i$ becomes a decomposition for the matrices~$A_i$ by reordering the rows of~$S$ and of~$U$, which does not affect the bounds. Hence, let~$A_i = L_i R_i$, and let~$A$,~$L$ and~$R$ denote the Kronecker products of the matrices~$A_i$,~$L_i$ and~$R_i$, respectively. Then for all~$x, y \in [q]^d$,
\begin{equation} \label{eq:expansion}
  A[x, y] = \prod_{i = 1}^d \, \sum_{v_i \in [q]} L_i[x_i, v_i] \cdot R_i[v_i, y_i] = \sum_{v \in [q]^d} L[x, v] \cdot R[v, y].
\end{equation}
Write~$v \leq x$ if~$v_i \leq x_i$ for all~$i$. As the matrices~$L_i$ are lower triangular and the matrices~$R_i$ are upper triangular, the term for~$v$ is zero unless~$v \leq x$ and~$v \leq y$.

Recall that~$|x|$ denotes the sum of the entries of~$x$, and let~$\mu = (q - 1) \, d / 2$ denote the average of this sum over all~$x \in [q]^d$. We call an index~$x \in [q]^d$ \emph{heavy} if~$|x| > \mu + d / 2$, \emph{light} if~$|x| < \mu - d / 2$, and \emph{typical} otherwise. Most indices are typical, as the sum of a random index is concentrated around~$\mu$; heavy and light indices are exceptional. The idea is to remove from~$A$ all heavy rows, all heavy columns, and all terms in \cref{eq:expansion} that belong to light indices~$v$, as these exceptional parts have low rank. What remains is the matrix~$S$ with entries
\begin{equation*}
  S[x, y] = \sum_{v \text{ not light}} L[x, v] \cdot R[v, y]
\end{equation*}
if neither~$x$ nor~$y$ is heavy, and with~$S[x, y] = 0$ otherwise. This matrix is sparse: in each nonzero term, the sum of~$v$ is almost as large as the sums of~$x$ and~$y$, and so~$v \leq x$ and~$v \leq y$ force~$v$ to be close to both~$x$ and~$y$. Formally, suppose that~$S[x, y] \neq 0$. Then~$x$ and~$y$ are not heavy, and there is an index~$v$ that is not light with~$v \leq x$ and~$v \leq y$. So both~$x - v$ and~$y - v$ are vectors of~$d$ nonnegative integers that sum to at most $(\mu + d / 2) - (\mu - d / 2) = d$. There are~\smash{$\binom{2d}{d} \leq 4^d$} such vectors. Hence, for a fixed row~$x$, there are at most~$4^d$ choices for~$v$, and then at most~$4^d$ choices for~$y$. That is, every row of~$S$ has at most~$16^d = 2^{O(d)}$ nonzero entries, and the same holds for every column by symmetry.

Next, we show that the matrix~$A - S$ has rank at most~$\ell + 2h$, where~$\ell$ denotes the number of light indices and~$h$ denotes the number of heavy indices. By definition, the matrix~$S$ is zero in the heavy rows and in the heavy columns, so there~$A - S$ coincides with~$A$. The submatrix of the~$h$ heavy rows has rank at most~$h$, and so does the submatrix of the~$h$ heavy columns. For all remaining entries, i.e., if neither~$x$ nor~$y$ is heavy, \cref{eq:expansion} and the definition of~$S$ give
\begin{equation*}
  (A - S)[x, y] = \sum_{v \text{ light}} L[x, v] \cdot R[v, y].
\end{equation*}
This submatrix is the product of a matrix with~$\ell$ columns and a matrix with~$\ell$ rows, so it has rank at most~$\ell$. As the three submatrices cover all entries of~$A - S$, the claim follows.

It remains to bound~$\ell$ and~$h$. Replacing each entry~$x_i$ by~$q - 1 - x_i$ turns an index with sum~$|x|$ into an index with sum~$2 \mu - |x|$, and thus turns the heavy indices into the light indices; so~$h = \ell$. To bound~$\ell$, pick~$v \in [q]^d$ uniformly at random. Then~$|v|$ is a sum of~$d$ independent random variables with values in~$[0, q - 1]$, and its expectation is~$\mu$. By Hoeffding's inequality, the probability that~$v$ is light is at most \smash{$e^{-2 (d / 2)^2 / (d (q - 1)^2)} \leq e^{-d / (2 q^2)}$}. Hence, the matrix~$A - S$ has rank at most~\smash{$3 \ell \leq 3 e^{-d / (2 q^2)} \cdot q^d = q^d / 2^{\Omega_q(d)}$}, and we can write~$A - S = UV$ for matrices~$U$ and~$V$ with this number of columns and rows. Finally, all steps are constructive: computing~$S$ by its definition and factoring~$A - S = UV$ by Gaussian elimination take time~$O(q^{3d})$.
\end{proof}

\end{document}